\documentclass[pra,reprint]{revtex4-2}
\usepackage{slashed} 
\usepackage{caption,subcaption} 
\usepackage{nccmath} 
\usepackage{times}
\usepackage{dsfont}
\usepackage{amsmath} 
\usepackage{amssymb} 
\usepackage{verbatim} 
\usepackage{graphicx} 
\usepackage{color} 
\usepackage{booktabs} 
\usepackage{empheq}
\usepackage{relsize}
\usepackage{fancyref}
\usepackage{xcolor,colortbl}
\definecolor{olive}{rgb}{0.3, 0.4, .1}
\definecolor{fore}{RGB}{249,242,215}
\definecolor{back}{RGB}{51,51,51}
\definecolor{title}{RGB}{255,0,90}
\definecolor{dgreen}{rgb}{0.,0.6,0.}
\definecolor{gold}{rgb}{1.,0.84,0.}
\definecolor{JungleGreen}{cmyk}{0.99,0,0.52,0}
\definecolor{BlueGreen}{cmyk}{0.85,0,0.33,0}
\definecolor{RawSienna}{cmyk}{0,0.72,1,0.45}
\definecolor{Magenta}{cmyk}{0,1,0,0}
\definecolor{lcyan}{rgb}{0.6,1,1}
\usepackage[usenames,dvipsnames,pdf]{pstricks}
\usepackage{epsfig}
\usepackage{pst-grad} 
\usepackage{pst-plot} 
\usepackage{pstricks-add}
\usepackage[off]{auto-pst-pdf} 
 
\newcommand{\lp}{\left(} \newcommand{\rp}{\right)} 
\newcommand{\lb}{\left\{} \newcommand{\rb}{\right\}} 
\newcommand{\ls}{\left[}  \newcommand{\rs}{\right]}

\newcommand{\cd}{\!\cdot\!}
\newcommand{\st}[1]{\slashed{#1}}

\newcommand{\mint}{\medint\int}
\mathchardef\mhy="2D   

\DeclareMathOperator{\Tr}{Tr}

\begin{document}
\setlength{\parskip}{6pt plus 2pt minus 1pt}
\title{On-shell factorisation and spinor helicity formalism for Furry picture amplitudes}
\author{A. Hartin}
\affiliation{Ludwig-Maximilians-Universit{\"a}t, Geschwister-Scholl-Platz 1
80539 Munich, Germany}
\date{\today}
\pacs{12.20.Ds,12.38.Lg }
\begin{abstract}
Modern amplitude techniques, consisting of BCFW factorisation and spinor helicity formalism (SHF), can be extended to strong field QED (SFQED), which is a QFT in a background electromagnetic field. By introducing a complex deformation along the background light front direction, internal Volkov propagators can be placed on shell. Higher order SFQED amplitudes factorise into products of on-shell three-point SFQED amplitudes, plus boundary terms arising from the contour at infinity. SHF for SFQED is achieved by adapting Volkov spinors. Using orthogonality properties of the kinetic momenta, it is shown that SFQED squared amplitude calculations can be written in a form similar to the equivalent QED calculation. A single complex momentum vector coupled to the background field and bridging space-time points, replaces the free momentum. This bridge momentum applies at all fermion lines in a general n-vertex SFQED squared amplitude. Its components consist of the kinetic momentum, dressed momentum contribution from the background field and a spin-rotation term, while the mass terms retain an explicit spin coupling to the background field. Thus, SFQED squared amplitude calculations are given a compact, physically transparent and easily calculable form.
\end{abstract}
\maketitle

\section{Introduction}

Strong field QED (SFQED) deals with particle physics processes in background fields (usually plane wave electromagnetic fields described by Volkov states), where the collective effect of the background field is included in quantised particle interactions. The Furry picture is employed, in which fermion field operators are coupled to the background field at Lagrangian level \cite{Furry51}. This leads to novel effects, such as a rest mass shift \cite{Bamber99,Sakai15}, assisted Schwinger production \cite{Hartin19a} and resonant transition rates \cite{Oleinik67,Oleinik68,Bos79a,Roshchup96,Hartin06}. In recent years there is an active program of study \cite{DiPiaz12,Hartin18a,Fedotov23} and a new series of dedicated SFQED experiments is planned \cite{LUXEcdr21,Yakimenko19}.

One issue which stands in the way of further development, is the analytic complexity of the theoretical description of SFQED processes beyond first order. The standard SFQED method of employing the Furry picture Volkov solutions and traces, leads to long unwieldy formulae which are difficult to cross-check, analyse and simulate. This prompts the introduction of a number of approximations, for instance that of the locally constant field approximation, which have limited applicability \cite{King13,IldKinSei19,PiaTamMeu19}. There remains a lack of clarity on exact analytic descriptions of many higher order phenomena. Fundamental studies, such as the convergence of SFQED perturbation theory, can only be estimated \cite{MirFed20,MirFed22,HeiIldKin21}.

The difficulty lies in the coupling of fermion phase and spinor to the background field. It is usually dealt with by Fourier transforming to infinite summations or integrations over momentum contributions from the background field. These appear at every vertex and within the conservation of 4-momentum. Second order calculations are already formidable \cite{Hartin06} and going beyond second order rigorously seems exceedingly difficult.

The SFQED community therefore needs a general method for Furry picture amplitudes that dramatically simplifies higher order calculations.

It is possible to use the pole structure of the Furry picture propagator to make unitarity cuts \cite{Ritus72,Ritus79}. SFQED cutting rules that have general applicability can be established. However, appeals to Ward identities to bypass gauge redundancies remain explicit. Practical application still requires considerable care \cite{Selivanov2026Cutting}. Light-front methods likewise separate second order processes into on-shell (``two-step'') and remaining (``one-step'') parts \cite{DinTor18,DinTor20,BraDiP20}.

As an alternative, one is drawn to the modern amplitude programme which employs BCFW recursion and spinor helicity formalism and leads to a significant simplification of squared amplitude calculations \cite{BCFW05,Elvang15,Arkani21,Ema24}. These methods usually require symmetries based on Poincar\'e invariance of the interacting states. SFQED appears to explicitly break these symmetries, since SFQED states are coupled to the background field which fluctuates across space-time. This seems to disqualify SFQED from employing these amplitude methods. A BCFW-type recursion for off-shell gluons sourced by classical colour currents \cite{Gelis26} and amplitudes on plane wave and curved backgrounds \cite{AdaCasMas18,AdaCriIld22} have nevertheless been studied.

The direction of the background field momentum is privileged with Volkov states. Transformations of the Volkov fermion momentum along this direction occur without coupling to the background field. In this respect only, the Volkov fermion appears to be free. This privileged direction is exploited to apply a BCFW-type deformation, which gives an on-shell derivation of the factorisation of Furry picture amplitudes into on-shell three-point amplitudes and boundary terms equivalent to light-front instantaneous terms \cite{KogSop70,DinTor18}.

Background-dressed spinor helicity variables have been introduced for gluons and massive scalars \cite{AdaIld19,AdaIld20,AdaIldMac21}. External Volkov fermions have been treated at amplitude level with worldline master formulas \cite{CopEdwIld24} and the Volkov spinor has been related to the on-shell spinor of the kinetic momentum \cite{IldKinTan20}.

Here, we apply a BCFW-type deformation along the background direction to separate Furry picture amplitudes into on-shell terms and boundary terms. We then apply spinor helicity methods to Volkov fermions which leads to the introduction of the bridge momentum: a general object, defined for any Volkov fermion line to which Volkov spinor mixed helicity outer products reduce exactly.

\section{Furry picture amplitude factorisation}

The goal of BCFW is to make a complex deformation of propagator momentum $p\rightarrow p+zq$ and to use a Cauchy integration to put the propagator on shell. This leads to factorisation of the propagator into a product of on-shell states. The method relies on the deformed amplitude being rational in the complex variable $z$, with known poles and controlled behaviour at large $z$.

Furry picture amplitudes rely on exact solutions $\psi_\text{px}$, the so called Volkov solutions of the Dirac equation in a plane wave electromagnetic background field \cite{Volkov35}. Explicitly, in both the wavefunction $\psi_\text{px}$ and propagator $G_\text{pxy}$, the Volkov spinor $E_\text{px}$ function and the action $S_\text{px}$ appear. These encapsulate the coupling of the fermion $p$ to the external field potential $eA(k\cd x)\equiv A_x$ and momentum $k$,

\begin{gather}
\psi_\text{px}=E_\text{px} u_\text{rp} \,e^{-iS_\text{px}}, \quad G_\text{pxy}=\mfrac{ E_\text{py}(\st{p}+m) \bar E_\text{px}}{p^2-m^2+i\varepsilon}\,e^{i(S_\text{px}-S_\text{py})}
 \notag\\
E_\text{px}=1-\mfrac{\st{A}_x\st{k}}{2k\cd p},\quad S_\text{px}=p\cd x+\mint^{k\cdot x}\!\text{d}\xi\mfrac{2A_\xi\cd p-A^2_\xi}{2k\cd p}  \end{gather}

A general complex deformation of the fermion momentum $p\rightarrow p+zq$ in the Volkov propagator, does not seem wise. Additional poles would be introduced into Volkov $E_\text{px}$ functions, and essential singularities would be introduced in the phase through $1/(k\cd p+zk\cd q)$.

Instead, we choose a specific deformation $p\rightarrow p+zk$ where $k$ is the light-like 4-momentum of the external field. Transformations along $k$ are special for SFQED in plane-wave electromagnetic backgrounds. Since $k^2=0,\,A\cd k=0$, it is clear that $p\rightarrow p+zk$ leaves the fermion-field coupling in $E_\text{px}, S_\text{px}$ unchanged.

So, with this specific deformation, we can have no more than linear terms of the deformed momentum in the Volkov propagator, which is the same case as in BCFW factorisation of perturbative QED,

\begin{gather}
G_\text{pxy}(zk)=\mfrac{E_\text{py}(\st{p}+m) \bar E_\text{px}+z\st{k}}{p^2-m^2+2zk\cd p+i\varepsilon}\,e^{i(S_\text{px}-S_\text{py})}
\end{gather}

To proceed, a deformed Furry picture amplitude $\mathcal{A}^\text{F}(z)$, with external legs which connect to the Volkov propagator $G_\text{pxy}$, is created. The deformation acts on the internal momentum only. Since momentum along $k$ is not conserved in general at a Furry vertex, no compensating deformation of the external legs is required, and they remain on shell.

The Cauchy integration is performed at fixed space-time points, before the Fourier transform of the Volkov phase, so $z$ is a formal parameter. It enters only through the propagator denominator and the numerator term $z\st{k}$.  The phase factor $e^{-i p\cdot(x-y)}$ which contributes to momentum conservation after the vertex integrals, is stripped before deformation, in the same way as the momentum-conserving delta function in the momentum-space BCFW construction.


We additionally truncate the amplitude to remove factors that are independent of $z$ and additional lines external to the propagator under consideration. We make the deformation $p_\text{off}\rightarrow p_\text{off}+zk$, switching terminology to now refer to on-shell momentum $p$ and off-shell momentum $p_\text{off}$. We obtain for the Cauchy integrand,

\begin{gather}
\mfrac{\mathcal{A}^\text{F}(z)}{z}=\mfrac{1}{z}\mfrac{E_\text{py} (\st{p}_\text{off}+m)\bar E_\text{px}+z\st{k}}{p_\text{off}^2-m^2+2zk\cd p+i\varepsilon} 
\end{gather}

With a full circle for the integration contour we will have three parts, the pole at $z=0$ which gives back the physical amplitude, the residue with the simple pole in the propagator denominator, and the boundary term at $|z|\rightarrow\infty$.

A contour integration with respect to complex variable $z$, which makes use of the pole at $z=z_p$ and puts the Volkov propagator on shell, can now be applied,

\begin{gather}
\mathcal{A}^\text{F}(0)=-\operatorname{Res}_{z=z_p}\ls\mfrac{\mathcal{A}^\text{F}(z)}{z}\rs+\mathcal{A}^\text{F}_\infty, \; z_p=-\mfrac{p_\text{off}^2-m^2}{2k\cd p} 
\end{gather}

The boundary term does not vanish. It is the part of the propagator not fixed by its on-shell residue, and corresponds to a contact term. In standard BCFW such terms are absent because the deformation acts on external legs, whose shifted polarisations fall off at large $z$ for suitable choice of the shifted legs \cite{ArkKap08}. This mechanism is not available here: our deformation acts only on the internal line, along the direction $k$ fixed by the background, and no external wavefunction depends on $z$.

At the $z_p$ pole the residue is a spin sum over on-shell Volkov states, so the Furry picture amplitude factorises into left and right three-point Furry picture amplitudes with propagator momentum on shell, divided by the off-shell propagator denominator, plus the boundary term,

\begin{gather}
\mathcal{A}^\text{F}(0)=\mfrac{\mathcal{A}_\text{L}^{\text{F}}\, \mathcal{A}_\text{R}^{\text{F}}}{p_\text{off}^2-m^2+i\varepsilon}+\mathcal{A}^\text{F}_\infty
\end{gather}

Since $z$ shifts only the light-front energy component of the internal momentum, the $z$ contour is a contour in light-front energy, and the result is equivalent to light-front methods, organised differently. Closing the contour in a half plane with the phase retained gives the light-front time-ordered propagator \cite{KogSop70,DinTor18,BraDiP20}. The instantaneous term there is the same as the boundary term here.

For an n-vertex Furry picture amplitude, this procedure applies recursively to each internal fermion line. So the n-vertex amplitude decomposes into an on-shell pole term and a boundary term for each propagator. The pole terms factorise into
gauge-invariant three-point Furry picture amplitudes with all legs on shell.

The resulting decomposition coincides with that of light-front quantisation with respect to the laser phase: an on-shell propagating part plus an instantaneous term. The BCFW route obtains it covariantly, without light-front coordinates, and before the light-front energy integral that generates the time ordering. The on-shell numerator then appears directly as an outer product of Volkov spinors, which allows the spinor helicity formalism to be applied.

\section{Spinor helicity formalism for Furry picture amplitudes} \label{sect:SHF}

To take advantage of on-shell factorisation of amplitudes one usually employs spinor helicity formalism (SHF) in which pure spin states are made manifest. BCFW factorisation puts all states on shell, and on-shell states are naturally helicity states. SHF avoids gauge redundancies and immediately expresses amplitudes in their simplest form.

In considering the extension of SHF to SFQED, it should be realised that the background field is classical and cannot introduce new quantum degrees of freedom. It is expected then that the advantages of SHF in terms of reducing the amplitude to two physical spin states will remain.

As is well known, the spinor brackets $|\hat p\rangle,|\hat p]$ represent the solutions to the Weyl equation for a massless fermion $\hat p$ \cite{BCFW05,Elvang15,Ema24}. The treatment can be extended for a massive fermion $p$ by using little group indices which are to be summed over \cite{Arkani21}. A background-dressed spinor helicity formalism was developed and applied to particular processes with massless and massive scalar states \cite{AdaIld19,AdaIld20,AdaIldMac21}.

Here we will apply SHF to massive SFQED fermions, with the aim of producing a general result for any tree level SFQED process. For the massive SFQED fermion spinors, we will treat little group indices and their sums as implicit in what follows.

A specific concern in extending SHF to the Furry picture, is the fact that the fermion spin is coupled to the background field. Just as it is impossible to form pure momentum states, Furry picture helicity states are inevitably coupled to space-time points. So we must adapt the formalism.

The Volkov spinor is made up of the free fermion spinor $u_\text{rp}$ and the Volkov $E_\text{px}$ function. The chirality state is obtained by using the chirality projectors $P_\pm$. Since $E_\text{px}$ is made up of an even number of gamma matrices, it does not introduce a chirality flip as regards passage of the chirality projector. So we can write an effective Volkov chirality state $|p_\text{x}\rangle$, labelled for its coupling to the space-time point $x$ as,

\begin{gather}
|p_x\rangle \equiv E_\text{px}|p\rangle \equiv E_\text{px} P_\text{+}u_\text{rp} = P_\text{+} E_\text{px}u_\text{rp}  , \; P_\pm\equiv \mfrac{1\pm\gamma_5}{2}
\end{gather}

This formulation is advantageous, because many of the properties of spinor brackets can be extended to Volkov chirality states. In particular we need anti-symmetry and the Fierz identity,

\begin{gather}
\langle p_\text{x}q_{\text{x}'}\rangle=-\langle q_{\text{x}'}p_\text{x}\rangle,\quad \langle p_\text{x} q_{\text{x}'}]=0 \notag\\
\langle q_\text{x} \st{\epsilon} p_{\text{x}}] \langle p_{\text{x}'} \st{\epsilon}^\ast q_{\text{x}'}]=2\langle q_\text{x} p_{\text{x}'}\rangle [p_{\text{x}}q_{\text{x}'}]
\end{gather}

Application of these rules to an SFQED helicity amplitude will result in the regular appearance of the Volkov spinor outer products like $|p_{\text{x}'}\rangle[p_\text{x}|$. These can be converted to slash vectors by adapting the usual relation,

\begin{gather}
|p_{\text{x}'}\rangle[p_\text{x}|+|p_{\text{x}'}]\langle p_\text{x}|\equiv E_{\text{px}'}\st{p}\bar E_\text{px}
\end{gather}

Since this form appears consistently throughout SFQED helicity amplitudes, it is in our interest to simplify it as much as possible.

Previously, it has been noted that the analytic description of SFQED squared amplitude calculations seems to be simpler if we use the kinetic momentum $\Pi_\text{px}$ \cite{Hartin16}. This kinetic momentum is obtained by taking the covariant derivative of the Volkov action. A relation between the kinetic momentum and free momentum is established with the aid of the Volkov $E_\text{px}$ function,

\begin{gather}
\Pi_\text{px} = (i\st{\partial}_\text{x}-A_\text{x})e^{-iS_\text{px}}, \quad E_\text{px}\st{p}=\st{\Pi}_\text{px}E_\text{px}
\end{gather}

Then, the Volkov spinor outer products can be expressed as,

\begin{gather}\label{eq:altspinor}
 |p_{\text{x}'}\rangle [p_\text{x}|+|p_{\text{x}'}]\langle p_\text{x}| \equiv \mfrac{\st{\Pi}_{\text{px}'}\st{k}\st{\Pi}_\text{px} + m^2\st{k}}{2k\cd p}\notag\\ 
 p_{\text{x}'}] [p_\text{x} \equiv m \mfrac{\st{k}\st{\Pi}_{\text{px}}+\st{\Pi}_{\text{px}'}\st{k}}{2k\cd p}
\end{gather}

Single slash vectors $\st{B}^\pm_\text{px}$ can be obtained for the mixed chirality outer products (see Appendix \ref{app1}). We bundle these together with the numerator of the boundary term, $\mathcal{N}_\infty$, which is absent for external lines. The $\st{B}^\pm_\text{px}$ contain a chiral part which depends on the chirality of the spinor outer product,

\begin{gather}
 |p_{\text{x}'}\rangle [p_\text{x}| \equiv P_+\lp\st{B}^+_\text{px}-\st{\mathcal{N}}_\infty\rp, \;\; |p_{\text{x}'}] \langle p_\text{x}| \equiv P_-\lp\st{B}^-_\text{px}- \st{\mathcal{N}}_\infty\rp \notag\\
 B^{\pm\mu}_\text{px}\equiv \Pi^\mu_{+\text{p}} + \mfrac{A_{\text{xx}'}^2}{4k\cd p} k^\mu +\mathcal{N}^\mu_\infty \pm i \eta^\mu_\text{p}, \label{eq:bridge}\\
 \eta^\mu_\text{p}\equiv\mfrac{\epsilon^{\mu\nu\rho\sigma}\Pi_{-\text{p}\nu} k_\rho \Pi_{+\text{p}\sigma}}{k\cd p},\, A_{\text{xx}'}\equiv A_\text{x}-A_{\text{x}'},\, \mathcal{N}^\mu_\infty\equiv \mfrac{p_\text{off}^2-m^2}{2k\cd p} k^\mu \notag
\end{gather}

The vector $B^\pm_\text{px}$ which spans space time points ($x,x'$), consists of the kinetic momentum averaged over the two points, a dressed momentum contribution from the external field, an axial term $\pm i\eta_\text{p}$ as well as the numerator of the boundary term. We have $B^{\pm2}=m^2$ for external lines, and $B^{\pm2}=p_\text{off}^2$ for internal lines.

 The axial term of $B^\pm_\text{px}$ is the spin dependent part of the relative spin rotation of the Volkov states at the two points $x,x'$, and has opposite sign in the two chirality brackets. The dressed momentum and axial term depend on the difference of the external field potential $A_{\text{xx}'}$ at the two bridged points ($x,x'$) \cite{Hartin16,DiP21,DiPFro22}.

It seems appropriate to refer to $B^\pm_\text{px}$ as bridge momenta. In the limit of vanishing external field strength, the bridge momenta $B^\pm_\text{px}$ reduces to free fermion momentum $p$ and the numerator of the boundary term.

The mass term for Volkov spinors arising from same chirality outer products contains the field dressing between the two points ($x,x'$). It likewise reverts to the free mass in the absence of the external field or when the external field is identical at the two ends of the bridged points,

\begin{gather}
p_{\text{x}'}] [p_\text{x} = m \ls 1+\mfrac{\not{\!A_{\text{xx}'}}\st{k}}{2k\cd p}\rs \equiv m U_p
\end{gather}

The application of BCFW and SHF has reduced the form of the SFQED squared amplitude calculation to almost the same as the free theory,

\begin{alignat}{3}
p\rangle [p &\equiv \st{p}\,, &\quad p][p &= m &\quad &\text{QED} \\
p_{\text{x}'}\rangle [p_\text{x} &\equiv \st{B}^+_\text{px}\,, &\quad p_{\text{x}'}] [p_\text{x} &\equiv m\, U^-_\text{p} &\quad &\text{SFQED} \notag
\end{alignat}

Let us illustrate with the squared amplitude calculation for two SFQED processes.

The one vertex SFQED Compton scattering $p_\text{i}\rightarrow p_\text{f}+k_\text{f}$, is a well studied calculation \cite{NikRit64a,NikRit64b,NarNikRit65}. The spinors are labelled $i,f$  for initial and final fermions with space-time labels $x,x'$.

The squared amplitude is reduced by the Fierz identity and the outer products as outlined above. There is a minus sign from the anti-commutation of massive fermion spinors as well as a factor of two from the implicit inclusion of the mirror chirality term,

\begin{align}
  2 & \langle f_\text{x} \st{\epsilon}_f i_{\text{x}}] \lp [ i_{\text{x}'} \st{\epsilon}^*_f f_{\text{x}'}\rangle+\langle i_{\text{x}'} \st{\epsilon}^*_f f_{\text{x}'}] \rp \\
  & = 4\lp \langle f_\text{x}f_{\text{x}'}\rangle [ i_{\text{x}}i_{\text{x}'}]-\langle f_\text{x}i_{\text{x}'}\rangle [ i_{\text{x}} f_{\text{x}'}] \rp \notag\\
  & = 16 m^2 - 8\, \text{Re}\lp B^+_\text{ix}\cd B^-_\text{fx}\rp = 8 m^2-2A_{\text{xx}'}^2 \ls \mfrac{k\cd p_\text{i}}{k\cd p_\text{f}}+\mfrac{k\cd p_\text{f}}{k\cd p_\text{i}}\rs \notag
\end{align}

The last step is obtained using conservation of momentum under the implied phase integrals. The relative sign of the bridge momentum chirality comes from the specifics of the mixed chirality brackets. Note also that the mass dressing $U_p$ drops out of the same chirality inner products $\langle f_\text{x}f_{\text{x}'}\rangle$ and $ [ i_{\text{x}}i_{\text{x}'}]$.

This result is identical to the literature result obtained using the usual trace method \cite{Hartin11a}.

We provide one more example, four chirality combinations of the direct channel of the two vertex SFQED Compton scattering $p_\text{i}+k_\text{i}\rightarrow p_\text{f}+k_\text{f}$ \cite{Hartin06}.

The SFQED BCFW procedure puts the propagator on shell. The propagator momentum is denoted differently for the amplitude $d$ and for the conjugate amplitude $e$ to make sure little group indices are summed together. For the bridge momentum we will have additional space-time points, $x,x',y,y'$.

Again, we implicitly include the mirror chirality term to ensure that the overall result is real,

\begin{align}
2 & \text{Re}\lb \langle f_\text{y}\st{\epsilon}_\text{f} d_\text{y}]\langle e_{\text{y}'}\st{\epsilon}^*_\text{f} f_{\text{y}'}] \langle d_\text{x}\st{\epsilon}_\text{i} i_\text{x}]\langle i_{\text{x}'}\st{\epsilon}^*_\text{i} e_{\text{x}'}] \rb \notag\\
&=8\text{Re}\lb\langle f_\text{y} e_{\text{y}'} \rangle [e_{\text{x}'} i_\text{x}]\langle i_{\text{x}'} d_\text{x}\rangle [d_\text{y} f_{\text{y}'}] \rb\\
& = 8\text{Re}\lb \Tr\ls P_+\st{B}^-_\text{e}\st{B}^-_\text{i}\st{B}^-_\text{d}\st{B}^-_\text{f}\rs\rb \notag \\
& = 8\text{Re}\lb\text{tr}\ls(B^-_\text{e}\cd\bar\sigma)(B^-_\text{i}\cd\sigma)(B^-_\text{d}\cd\bar\sigma)(B^-_\text{f}\cd\sigma)\rs\rb \notag
\end{align}

In the last step the chirality projector $P_+$ has been absorbed by passing to two-component form in the Weyl basis, with $\sigma^\mu=(1,\vec{\sigma})$ and $\bar\sigma^\mu=(1,-\vec{\sigma})$ built from Pauli spin matrices, alternating along the chain. The integrand is then the trace of a product of four $2\times2$ complex matrices built directly from the bridge momenta (cf. the two-component formulation of Volkov states and propagator in \cite{DiP21,DiPFro22}).

The choice of $P_+$ is merely a convention. It determines the signs of the axial parts of the bridge momenta. But overall, the result is real. If we had chosen  $P_-$ instead, we would have just obtained the complex conjugate of the bridge momenta, leading to the same result.

A mass term is obtained in similar fashion,

\begin{align}
2 & \text{Re}\lb \langle f_\text{y}\st{\epsilon}_\text{f} d_\text{y}]\langle e_{\text{y}'}\st{\epsilon}^*_\text{f} f_{\text{y}'}] [ d_\text{x}\st{\epsilon}_\text{i} i_\text{x}\rangle[ i_{\text{x}'}\st{\epsilon}^*_\text{i} e_{\text{x}'}\rangle \rb \notag\\
&=8\text{Re}\lb\langle f_\text{y} e_{\text{y}'} \rangle \langle e_{\text{x}'} i_\text{x}\rangle [ i_{\text{x}'} d_\text{x}] [d_\text{y} f_{\text{y}'}] \rb\\
& = 8m^2\text{Re}\lb \Tr\ls P_+ \bar U_\text{e}\st{B}^+_\text{i} \bar U_\text{d}\st{B}^-_\text{f}\rs\rb \notag \\
& = 8m^2\text{Re}\lb\Tr\ls \bar U^+_\text{e}(B^+_\text{i}\cd\bar\sigma)\bar U^-_\text{d}(B^-_\text{f}\cd\sigma)\rs\rb \notag
\end{align}

The projector again picks out the two component forms of the mass dressing,

\begin{gather}
\bar U^-_\text{d} \to\mathbf{1}-\mfrac{(k\cd\sigma)(\Pi_{-\text{d}}\cd\bar\sigma)}{k\cd p_\text{d}} \\
\bar U^+_\text{e} \to\mathbf{1}-\mfrac{(k\cd\bar\sigma)(\Pi_{-\text{e}}\cd\sigma)}{k\cd p_\text{e}} \notag
\end{gather}

As a cross-check, in the limit of vanishing background field strength, the bridge momenta reduce to free momenta, the mass dressing reduces and the literature result for QED Compton scattering is obtained (see e.g. Sec. 8.6 of \cite{ManSha84}).

For the class of SFQED processes that have QED equivalents, it is possible to obtain the SFQED result by using known QED traces, before conservation of momentum rules are applied, and substituting bridge momenta for free momenta. One needs to keep track of the space-time labels, the chirality and to apply the boundary terms appropriately.

In the Weyl form, each chirality combination can be written as the trace of a short product of $2\times2$ matrices built from the complex bridge momenta, $k$ and $\Pi_{-\text{p}}$. For numerical evaluation we have two options. We can Fourier transform to harmonics and special functions using the simple analytic structure of the bridge momenta. That works well for some field configurations like a monochromatic circularly polarised field. For other fields, the matrices can be computed once per phase point, which makes the integrand straightforward to evaluate numerically.

\section{Conclusion}

The modern amplitude program was applied here to strong field QED (SFQED) to obtain a form of squared amplitude results which apply to any number of vertices. The combination of BCFW, which puts Volkov propagators on shell, and spinor helicity formalism (SHF) for Volkov spinors, leads to significant analytic simplification.

BCFW was applied to SFQED despite the lack of Poincar\'e invariance, as an on-shell derivation of the factorisation into on-shell and boundary contributions. The key to the method is to find an invariant direction with respect to coupling to the background field, in which to deform the SFQED propagator momentum. In SFQED with Volkov solutions, this is naturally the light front direction of the background field. Motion of the Volkov fermion along this direction appears to be free with respect to coupling with the background field. 

The deformation acts on internal momenta only, which is allowed because momentum along $k$ is not conserved at Furry vertices; external states stay on shell, and the contour at infinity supplies the light-front instantaneous term. The same technique can be extended to other background field theories as long as a similarly invariant direction can be found.

SHF for Volkov states was applied to massive fermion lines, both internal and external. The coupling of the Volkov fermion spin to the background field consists of an even number of gamma matrices, making a redefinition of the spinor a straightforward matter. Important spinor relations in the helicity formalism can be applied for these SFQED spinors leading to chirality combination terms which make up the squared amplitude for SFQED processes. 

The main new element of this work is the extension of background-dressed spinor helicity methods to spin-summed squared amplitudes with Volkov fermions. The Volkov spinor outer products reduce to a single complex bridge momentum and a dressed mass, so that squared amplitudes take the form of free-theory spinor helicity traces in which the field enters only through these two objects. This was demonstrated for one-vertex SFQED Compton scattering, and illustrated for four chirality combinations of the two-vertex process.

The physical content of the bridge momentum is contained in the spanning of the fermion between two space-time points. It consists of the kinetic momentum averaged over the two points, a dressed momentum contribution from the background field that depends on the field difference between space-time points, a spin rotation term and the boundary term of the Cauchy integration (see Eq. \eqref{eq:bridge}). The dressed momentum contribution is related to the ponderomotive shift, to which it reduces on averaging over the background field cycle.

Analytic squared amplitudes involving massive Volkov fermions are therefore simple to write down and physically transparent. Proceeding to numerical results should be easier than using long formulae containing 4-vector scalar products. Nevertheless, the coupling of momenta and mass terms to the background field is irreducible, and the full evaluation of higher order processes therefore remains a substantial task.

Natural follow-on work includes the full evaluation of the two vertex SFQED Compton scattering using these techniques. A numerical study of two-vertex Compton scattering in the bridge momentum representation, will allow a direct comparison with traditional trace methods. Since the deformation used here relies only on a null symmetry direction of the background, the same on-shell construction should extend to gravitational plane waves and other null backgrounds \cite{AdaCasMas18,AdaCriIld22}. We expect to show in further work, that these methods can be extended for SFQED loops as well.

\begin{acknowledgments}
The author thanks A. Ilderton for helpful correspondence.
\end{acknowledgments}

\appendix\section{Reduction of Volkov spinor outer products}\label{app1}

We aim to reduce the Volkov spinor bracket outer products $p_{\text{x}'}\rangle[p_\text{x}$ and $p_{\text{x}'}][p_\text{x}$ to a simple form. In any SFQED amplitude, these outer products will appear in a spinor chain so that they can be replaced by slash vector equivalents.

It will prove advantageous to convert to a representation with kinetic momentum vectors $\Pi_\text{px}$. For that, we use a relation involving the Volkov function $E_\text{px}$, and we form orthogonal combinations of the kinetic momentum vectors,

\begin{gather}\label{appeq1}
E_\text{px} \st{p} = \st{\Pi}_\text{px} E_\text{px}, \quad \Pi_{\pm\text{p}}\equiv\tfrac{1}{2}(\Pi_\text{px}\pm\Pi_{\text{px}'}) \\
\Pi_\text{px}^2=m^2,\quad \Pi_{+\text{p}}\cd \Pi_{-\text{p}}=0, \quad k\cd  \Pi_{-\text{p}}=0, \quad  \notag
\end{gather}

This leads to a slash vector representation for spinor outer product involving the kinetic momentum,

\begin{gather}\label{eq:brack}
|p_{\text{x}'}\rangle [p_\text{x}|+|p_{\text{x}'}] \langle p_\text{x}| \equiv \st{\Pi}_{\text{+p}}+\mfrac{\Pi^2_{-\text{p}}}{k\cd p}\st{k} +\mfrac{\st{\Pi}_{+\text{p}}\st{k}\st{\Pi}_{-\text{p}}-\st{\Pi}_{-\text{p}}\st{k}\st{\Pi}_{+\text{p}}}{2k\cd p} \notag\\
|p_{\text{x}'}] [p_\text{x}| \equiv m \ls 1+\mfrac{\st{k}\st{\Pi}_{-\text{p}}}{k\cd p} \rs
\end{gather}

The last term of the mixed chirality outer product is an antisymmetrised product of three slash vectors, which can be written as an axial vector,

\begin{gather}
\mfrac{\st{\Pi}_{+\text{p}}\st{k}\st{\Pi}_{-\text{p}}-\st{\Pi}_{-\text{p}}\st{k}\st{\Pi}_{+\text{p}}}{2k\cd p}=i\gamma_5\st{\eta}_\text{p} \\
\text{with } \eta^\mu_\text{p}\equiv\mfrac{\epsilon^{\mu\nu\rho\sigma}\Pi_{-\text{p}\nu} k_\rho \Pi_{+\text{p}\sigma}}{k\cd p}, \quad\varepsilon_{0123} = +1\notag
\end{gather}

Each mixed chirality outer product carries a chirality projector, $|p_{\text{x}'}\rangle[p_\text{x}| \propto P_+$ and $|p_{\text{x}'}]\langle p_\text{x}|\propto P_-$. The projectors ensure that the axial term reduces in each case to an ordinary slash vector of opposite sign,

\begin{equation}
P_\pm\, i\gamma_5\st{\eta}_\text{p}=\pm\, i\,P_\pm\st{\eta}_\text{p}
\label{eq:A4}
\end{equation}

Combining all terms, we can write a single momentum vector with two chirality branches. We combine it together with the boundary term of the BCFW Cauchy integration,

\begin{gather}
|p_{\text{x}'}\rangle[p_\text{x}|=P_+\big(\st{B}^+_\text{px}-\st{\mathcal{N}}_\infty\big),\quad
|p_{\text{x}'}]\langle p_\text{x}|=P_-\big(\st{B}^-_\text{px}-\st{\mathcal{N}}_\infty\big),\notag\\
B^{\pm\mu}_\text{px}\equiv \Pi^\mu_{+\text{p}} + \mfrac{A_{\text{xx}'}^2}{4k\cd p} k^\mu +\mathcal{N}^\mu_\infty \pm i \eta^\mu_\text{p}, \\
 \eta^\mu_\text{p}\equiv\mfrac{\epsilon^{\mu\nu\rho\sigma}\Pi_{-\text{p}\nu} k_\rho \Pi_{+\text{p}\sigma}}{k\cd p},\, A_{\text{xx}'}\equiv A_\text{x}-A_{\text{x}'},\, \mathcal{N}^\mu_\infty\equiv \mfrac{p_\text{off}^2-m^2}{2k\cd p} k^\mu \notag
\end{gather}

\bibliographystyle{unsrtnat}
\bibliography{/home/hartin/Physics_Research/mypapers/hartin_bibliography}

\end{document}